\documentclass{jaa}
\usepackage{natbib}
\usepackage{graphicx}
\usepackage{amsmath}
\usepackage{subcaption}
\usepackage{placeins}
\usepackage{dblfloatfix}
\usepackage[plainpages=false, colorlinks=true, anchorcolor=blue, linkcolor=blue, citecolor=blue, bookmarks=false]{hyperref}
\newcommand{\rthis}[1]{\textcolor{black}{#1}} 


\begin{document}\sloppy

\title{Identifying Pulsar Candidates from PLUIDs: Cross-matching 4FGL-DR4 with eRASS1 X-ray Sources}

\author{Vishal  Yalavarti\textsuperscript{1} and  Shantanu Desai\textsuperscript{2,*}}
\affilOne{\textsuperscript{1,2}Department of Physics, IIT Hyderabad, Kandi, Telangana 502284}

\twocolumn[{

\maketitle

\corres{shntn05@gmail.com}

\msinfo{1 June 2015}{1 June 2015}

\begin{abstract}
Of the $\sim$2600 unassociated sources in the Fourth \textit{Fermi}-LAT Source Catalog Data Release 4 (4FGL-DR4), 1051 have been classified as Pulsar-Like Unidentified Sources (PLUIDs) based on their spectral curvature, low variability, and low-energy spectral peaks. We cross-match these  PLUIDs against the eROSITA eRASS1 X-ray catalog using a likelihood-ratio framework adapted for the positional uncertainties of both surveys, with candidate counterparts identified via a two-pass algorithm and the global counterpart fraction, $Q$, estimated directly from the background-subtracted excess of eRASS1 sources within the Fermi-LAT localization regions, following the original formalism of \citet{1992MNRAS.259..413S}. We obtain $Q\simeq0.0157$, indicating that only a modest fraction of PLUIDs are expected to possess a firmly detectable eRASS1 counterpart within our search criteria. No PLUID entry reaches the conventional $P_{\rm assoc}>0.5$ threshold for a secure association.
We identify several low-confidence candidate associations with \(P_{\rm assoc}>0.1\), some of which also appear in the independent Fermi–eROSITA cross-match of Liang et al. (2026). However, our randomized-catalog analysis indicates that these associations are not statistically distinguishable from chance coincidences.  These results indicate that the majority of PLUIDs remain undetected in eRASS1 at current sensitivity, but the catalog of candidate associations presented here provides a starting point for future targeted, deeper X-ray follow-up aimed at confirming individual PLUID counterparts.
\end{abstract}

}]

\doinum{}
\artcitid{}
\volnum{}
\year{2026}
\pgrange{}
\setcounter{page}{1}
\lp{9}

\section{Introduction}
\label{sec:intro}

The \textit{Fermi} Large Area Telescope (LAT) has continuously surveyed the gamma-ray sky since 2008~\citep{Thompson}, providing the most sensitive all-sky view at GeV energies. The Fourth \textit{Fermi}-LAT Source Catalog Data Release 4 (4FGL-DR4) contains 7195 gamma-ray sources detected above a significance threshold of $4\sigma$~\citep{Ballet2023,Ballet2026}. Although most of these candidates have been identified as blazars or pulsars, a substantial fraction of these sources ($\sim 2600$) remain unassociated with known astrophysical objects.
Despite extensive follow-up observations and significant advances in source classification techniques~\citep{Ulgiati2025,Negro2023,Mayer2024,Himes2025,Manna2025}, a significant number of sources remain unidentified. Determining the nature of these unidentified gamma-ray sources remains one of the major challenges in high-energy astrophysics and is essential for obtaining a complete census of Galactic and extragalactic gamma-ray populations.

A particularly promising subset of these unidentified sources consists of the Pulsar-Like Unidentified Sources (PLUIDs), introduced by \citet{Lorimer2025}. These objects exhibit gamma-ray characteristics commonly associated with pulsars, including low variability, significant spectral curvature, and spectral energy distributions peaking at a few GeV. 
We note that Fermi-LAT has detected close to 300 pulsars, which is about 10\% of the known pulsar population.
Such properties make PLUIDs compelling candidates for previously undiscovered neutron stars, including both young radio-quiet pulsars and millisecond pulsars (MSPs). The Lorimer selection identified 1057 pulsar-like unidentified sources within the 4FGL-DR4 catalog, of which 1051 retain the positional information required for the statistical cross-match performed here (see Sect.~\ref{sec:data}), providing a large and well-defined sample for further investigation.

The first eROSITA All-Sky Survey (eRASS1) has produced the deepest soft X-ray all-sky survey to date, yielding a catalog of nearly one million X-ray sources~\citep{Merloni2024}. X-ray emission is a common characteristic of neutron stars, arising from a combination of thermal radiation from the stellar surface, magnetospheric processes, and, in some cases, pulsar wind nebulae. Consequently, identifying X-ray counterparts to unidentified gamma-ray sources can provide valuable constraints on their astrophysical nature. The combination of the sensitive eRASS1 survey and the precise source catalog makes eROSITA well suited for identifying potential X-ray counterparts to unidentified \textit{Fermi}-LAT sources.

In this work, we perform a systematic cross-correlation between the sample of 1051 PLUIDs and the eRASS1 source catalog. Candidate X-ray counterparts are evaluated using a likelihood-ratio framework that combines positional uncertainties with the local surface density of background X-ray sources. Our methodology is based on the likelihood formalism of \citet{1992MNRAS.259..413S}, adapted to account for the positional uncertainties of both the \textit{Fermi}-LAT and eRASS1 catalogs. In ~\ref{app:zhang}, we also utilize the approach in ~\cite{Zhang2022} for the matching.

The resulting candidate associations provide a basis for identifying potential X-ray counterparts to pulsar-like unidentified gamma-ray sources.
We emphasize throughout that a high spatial/X-ray association probability identifies a plausible X-ray counterpart to a PLUID; it does not by itself confirm that the counterpart is a pulsar, which requires additional multi-wavelength or timing confirmation.

We note that a previous search for spatial coincidences between all unidentified sources in Fermi-LAT and eROSITA was done in \citet{Mayer2024}\footnote{\citep{Mayer2024} used an internal unpublished version of the eROSITA mission (eRASS:4), which has about 3 million X-ray sources, compared to the $\sim$ 1 million  X-ray sources available in the eRASS1 catalog used in this work.}.  This work constructed a gamma-ray-based prior via a machine-learned random forest classifier and combine it with a data-driven X-ray-to-gamma-ray flux-ratio model, fitted  separately for AGN, young pulsars, and MSPs, to predict the expected X-ray flux of each candidate type, yielding a three-way posterior probability ($P^{\rm YNG}_i$, $P^{\rm MSP}_i$, $P^{\rm AGN}_i$) per candidate. Our method does not attempt to classify candidates into pulsar subtypes (young or MSP) or explicitly separate pulsar-like from AGN-like X-ray flux expectations. It produces a single, purely likelihood-ratio-based association probability per candidate, combining spatial coincidence with a single empirically derived X-ray counterpart-flux distribution, rather than the class- and gamma-ray-flux-conditioned X-ray priors used by \citet{Mayer2024}. It leaves the pulsar-versus-AGN distinction to be assessed afterward via ancillary diagnostics (flux ratios, spectral curvature, $N_{\rm H}$) rather than built into the matching probability itself. A closely related, independent cross-match of unassociated \textit{Fermi}-LAT sources against eROSITA was also carried out by \citet{Liang2026}.

The manuscript is structured as follows. The observational data  used for the analysis is described in Sect.~\ref{sec:data} Our cross-matching procedure is outlined in Sect.~\ref{sec:pluidmatch} The results from the cross-matching procedure  are discussed  in Sect. ~\ref{sec:results} We conclude in Sect.~\ref{sec:conclusions}

\section{Observational Data}
\label{sec:data}


\subsection{eROSITA eRASS1 Catalog}
Candidate X-ray counterparts were identified using the first eROSITA All-Sky Survey source catalog (eRASS1; \citealt{Merloni2024}). eRASS1 represents the first all-sky survey conducted by the eROSITA telescope on board the \textit{Spectrum-Roentgen-Gamma} mission and currently provides the deepest soft X-ray view of the sky.\footnote{When this manuscript was completed eROSITA had  released its second data release, viz eRASS:3~\citep{eRASS3}. The results of the  cross-correlation analysis  with eRASS:3 will be reported in a future work.}

The eRASS1 catalog contains approximately $9.3\times 10^{5}$ X-ray sources detected in the western Galactic hemisphere. For each source, the catalog provides celestial coordinates, positional uncertainties, detection likelihoods, count rates, and flux measurements across multiple energy bands.  In this work, we use the source positions, positional uncertainties, broad-band X-ray flux [\(\mathrm{ML\_FLUX\_0}\),measured in the 0.2-2.3 keV band] required for the statistical counterpart identification and subsequent multi-wavelength analysis.

We use the eRASS1 point-source sample with the baseline cuts
\(\mathrm{DET\_LIKE}_0 \geq 6\) and \(\mathrm{EXT\_LIKE}=0\), excluding extended
sources from the statistical point-source match \citep{Merloni2024}.  These two criteria (\(\mathrm{DET\_LIKE}_0\) and \(\mathrm{EXT\_LIKE}\)) constitute the complete set of quality cuts applied to the eRASS1 catalog in this work; no additional eRASS quality-flag cut is used.

\subsection{PLUID Selection}

The primary gamma-ray sample used in this work is drawn from the Fourth \textit{Fermi}-LAT Source Catalog Data Release 4 (4FGL-DR4; \citealt{Ballet2023}), which is based on 14 years of observations obtained by the \textit{Fermi} Large Area Telescope (LAT). The catalog contains 7195 gamma-ray sources detected above 50 MeV and provides source positions, localization uncertainties, spectral parameters, variability metrics, and association information.

\begin{figure*}[!t]
\centering

\begin{subfigure}{\textwidth}
    \centering    \includegraphics[width=0.84\textwidth,height=0.25\textheight,keepaspectratio]{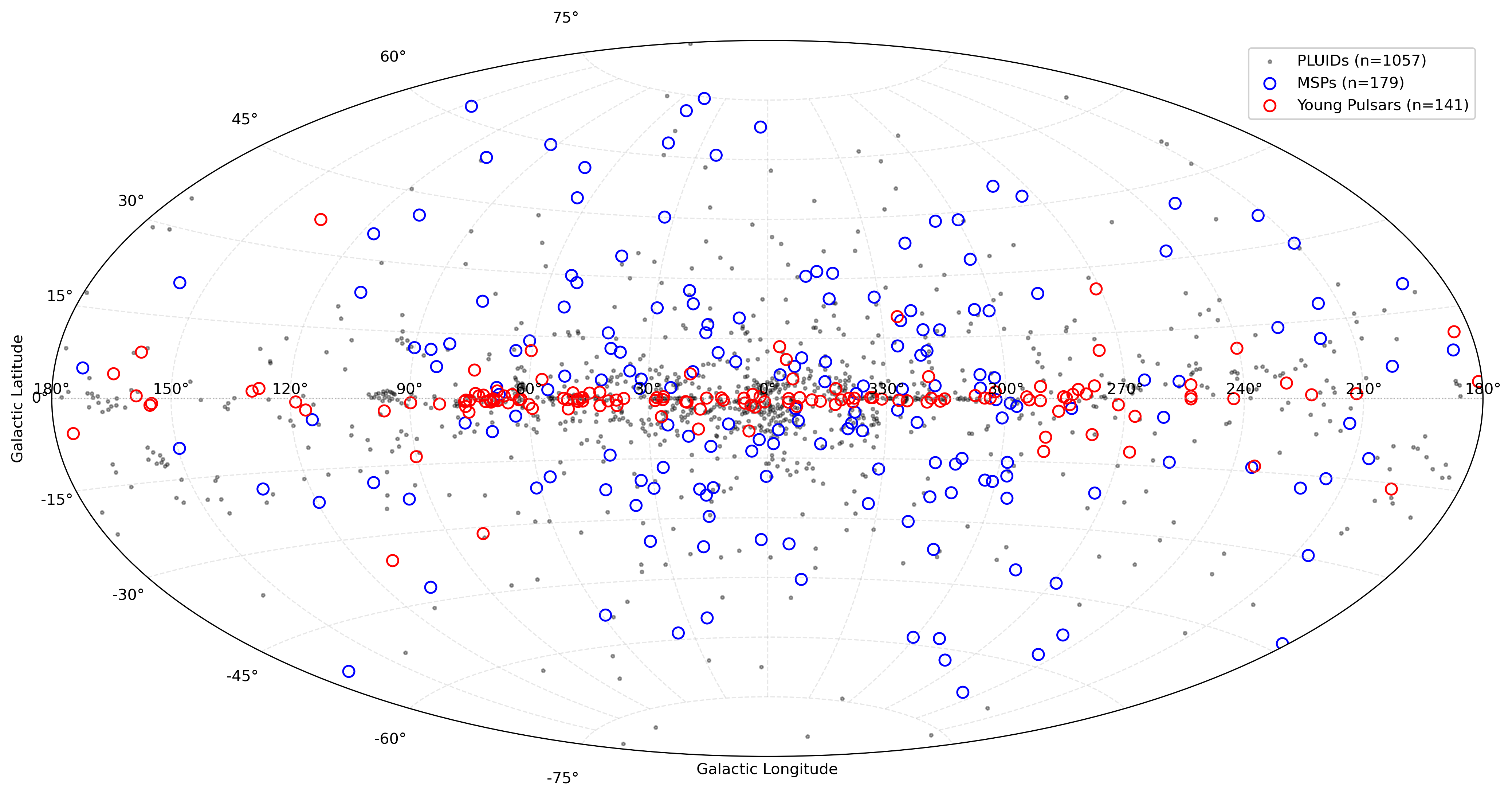}
    \caption{Distribution of PLUIDs and known gamma-ray pulsars in Galactic coordinates. Known canonical pulsars are shown in red, known millisecond pulsars are shown in blue, and PLUIDs are shown in black.}
    \label{fig:pluid_skymap}
\end{subfigure}

\vspace{0.15cm}

\begin{subfigure}{0.48\textwidth}
    \centering
    \includegraphics[width=\textwidth,height=0.18\textheight,keepaspectratio]{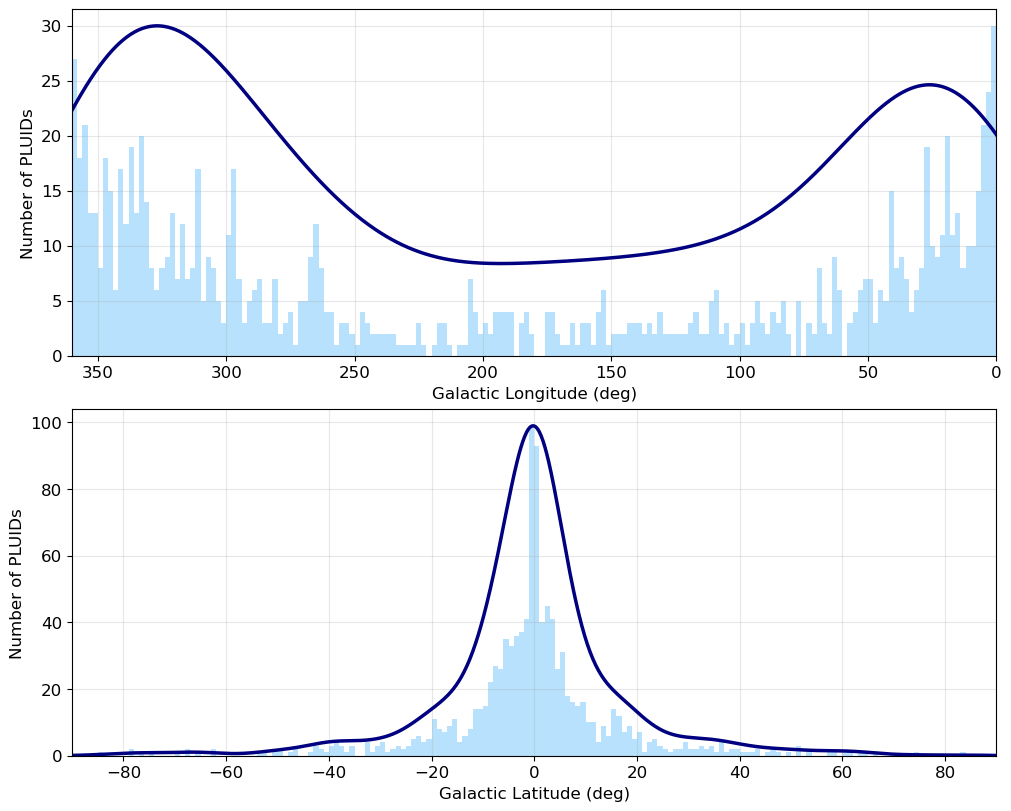}
    \caption{Galactic longitude and latitude distributions of the 1051 PLUIDs.}
    \label{fig:pluid_dist}
\end{subfigure}
\hfill
\begin{subfigure}{0.5\textwidth}
    \centering
    \includegraphics[width=\textwidth,height=0.25\textheight,keepaspectratio]{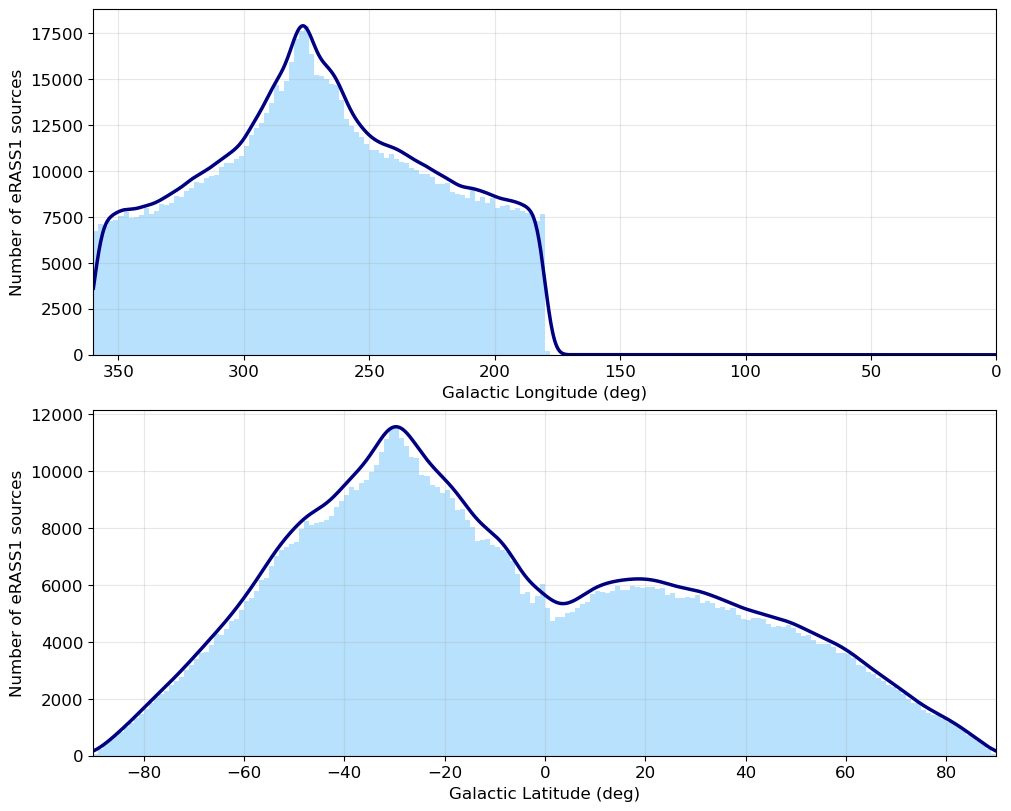}
    \caption{Galactic longitude and latitude distributions of the eRASS1 sources used in this work.}
    \label{fig:erass_dist}
\end{subfigure}

\caption{
Overview of the source populations used in this work. (a) Sky distribution of the 1051 Pulsar-Like Unidentified Sources (PLUIDs) together with known canonical and millisecond gamma-ray pulsars. (b) Galactic longitude and latitude distributions of the PLUID sample. (c) Corresponding Galactic coordinate distributions of the valid eRASS1 sources employed in the statistical cross-matching analysis. The solid blue curves in panels (b) and (c) represent kernel density estimates of the underlying distributions. 
}

\label{fig:datasets}
\end{figure*}

The Pulsar-Like Unidentified Source (PLUID) sample analyzed in this work was adopted from the catalog compiled by \citet{Lorimer2025}. The purpose of the PLUID framework is to identify unassociated \textit{Fermi}-LAT sources whose gamma-ray properties closely resemble those of known pulsars while minimizing contamination from active galactic nuclei (AGN) and other variable gamma-ray emitters. The selection is motivated by the characteristic observational properties of gamma-ray pulsars, which typically exhibit steady emission, pronounced spectral curvature, and spectral energy distributions that peak at a few GeV~\citep{Smith}. Figure~\ref{fig:datasets} shows the sky distribution of the resulting PLUID sample alongside known gamma-ray pulsars, together with the Galactic longitude and latitude distributions of both the PLUIDs and the eRASS1 sources used in the subsequent cross-match; as expected, both populations are noticeably concentrated toward the Galactic plane.

The PLUID selection is based entirely on 4FGL-DR4 gamma-ray observables, and candidate sources are required to satisfy the following criteria~\citep{Lorimer2025}:
\begin{enumerate}
    \item The source must be unassociated in the 4FGL-DR4 catalog.
    
    \item The gamma-ray spectrum must be described by a log-parabola model, indicating significant spectral curvature.
    
    \item The source must exhibit little long-term variability, quantified by
    \begin{equation}
        \mathrm{Variability\ Index} < 24.7,
    \end{equation}
    corresponding to the threshold below which a source is consistent with being steady at the 99\% confidence level in the 4FGL framework. 
    
    \item The spectral energy distribution must peak at energies below approximately
    \begin{equation}
        E_{\rm peak} \lesssim 4~{\rm GeV},
    \end{equation}
    consistent with the observed spectral cutoffs of many gamma-ray pulsars. 
\end{enumerate}

These criteria preferentially select sources with gamma-ray characteristics similar to those of both canonical pulsars and millisecond pulsars (MSPs). In contrast, AGNs---the dominant source class among unassociated high-latitude gamma-ray sources---typically display stronger variability and spectra that are less strongly curved. As a result, the PLUID selection provides an efficient method for isolating promising pulsar candidates from the larger population of unidentified \textit{Fermi}-LAT sources.

The original PLUID catalog  (based on the aforementioned selection criteria) contains 1057 sources selected from the 2428 unassociated objects in 4FGL-DR4. For the present analysis, sources lacking the positional information required for the statistical cross-matching procedure were removed, resulting in a final sample of 1051 PLUIDs. For each source, we retain the celestial and Galactic coordinates, localization ellipse parameters, variability measurements, and spectral quantities required for subsequent analyses.

\section{Cross-Match Algorithm}
\label{sec:pluidmatch}
The spatial likelihood of each candidate X-ray counterpart was computed using the elliptical Gaussian formalism~\citep{1992MNRAS.259..413S}, which we describe below.

\subsection{Spatial Likelihood and Density Model Construction}
\label{sec:spatial}

 The published 95\% Fermi-LAT confidence ellipse was converted to its corresponding $1\sigma$ semi-major and semi-minor axes, and the normalized \rthis{squared} Mahalanobis distance was calculated as follows:
\begin{equation}
S^2=
\left(\frac{r_a}{\sigma_a}\right)^2+
\left(\frac{r_b}{\sigma_b}\right)^2,
\label{eq:S}
\end{equation}
where $r_a$ and $r_b$ are the positional offsets along the rotated ellipse axes. The spatial probability density is then
determined as follows:
\begin{equation}
f(r)=
\frac{1}{2\pi\sigma_a\sigma_b}
\exp\left(-\frac{S^2}{2}\right).
\label{eq:f}
\end{equation}

The quantity $f(r)$ captures only the positional agreement between a candidate pair and does not by itself distinguish a true counterpart from a chance superposition. To do so, we additionally require the X-ray flux distributions expected for genuine counterparts and for unrelated background sources. Once constructed (see below), these three quantities are combined into a single likelihood ratio for each candidate counterpart,
\begin{equation}
L_i=\frac{q(m_i)\,f(r_i)}{n(m_i)},
\label{eq:L}
\end{equation}
where $f(r_i)$ is the spatial probability density (cf. Eq.~\ref{eq:f}), $q(m_i)$ is the prior counterpart distribution, and $n(m_i)$ is the local background source density, evaluated for candidate $i$. This likelihood ratio forms the basis of the posterior probability estimation described in Sect.~\ref{sec:qest}. We describe the construction of $q(m)$ and $n(m)$ below.

The background source density, $n(m)$, and the counterpart-flux \emph{shape}  were estimated using Gaussian kernel density estimation (KDE) in logarithmic X-ray flux space. The background density $n(m)$ retains its local surface-density normalization (units deg$^{-2}$\,dex$^{-1}$; see Sect.~\ref{sec:workspace}) and is derived from sources within the local background field described in Sect.~\ref{sec:workspace}. The counterpart-flux shape is obtained by subtracting the area-normalized background density from the area-normalized candidate-source density within the $4\sigma$ search ellipses,
\begin{equation}
q_{\rm shape}(m)\propto
n_{\mathrm{inner}}(m)-n_{\mathrm{bg}}(m),
\end{equation}
with negative values clipped to zero, and is normalized such that
\begin{equation}
\int q_{\rm shape}(m)\,dm = 1,
\end{equation}
i.e.\ $q_{\rm shape}(m)$ is the conditional probability density of a counterpart's flux \emph{given that} a genuine counterpart is present. The final counterpart prior entering the likelihood ratio (Eq.~\ref{eq:L}) is then obtained by rescaling this shape by the global counterpart fraction $Q$ (Sect.~\ref{sec:qest}),
\begin{equation}
q(m) = Q\,q_{\rm shape}(m),
\end{equation}
so that
\begin{equation}
\int q(m)\,dm = Q,
\label{eq:Q}
\end{equation}
where $q(m)$ has the units of dex$^{-1}$, consistent with the Sutherland--Saunders convention used for the posterior probability in Eq.~\ref{eq:passoc} below. This two-step normalization -- a shape normalized to unity in this subsection, subsequently rescaled by $Q$ once estimated in Sect.~\ref{sec:qest} -- resolves the apparent inconsistency  between a stated $\int q\,dm=1$ normalization and the $\int q\,dm=Q$ convention required by the adopted posterior formula.

Both $n(m)$ and $q_{\rm shape}(m)$ were evaluated by interpolation over a uniform logarithmic flux grid, providing smooth, dimensionally consistent density functions for the likelihood ratio $L_i$ defined above.

\subsection{Candidate Selection and Likelihood-Ratio Workspace Construction}
\label{sec:workspace}
We have accounted for  the eROSITA covariance  and the combined covariance is given by:
\[
\sigma_{a}^{2}
=
\sigma_{a,\mathrm{Fermi}}^{2}
+
\sigma_{a,\mathrm{eROSITA}}^{2},
\]
with an analogous expression for the semi-minor axis:
\[
\sigma_{b}^{2}
=
\sigma_{b,\mathrm{Fermi}}^{2}
+
\sigma_{b,\mathrm{eROSITA}}^{2}.
\]
This combined-covariance definition is used everywhere $\sigma_a,\sigma_b$ appear above, i.e.\ in Eq.~\ref{eq:f} and in Eqs.~9--\ref{eq:abg}.
The cross-matching procedure was implemented as a two-pass algorithm. In the first pass, each Fermi-LAT source was searched for candidate eRASS1 counterparts within a $4\sigma$ uncertainty ellipse. A circular pre-selection of radius $4\sigma_{\rm major}$ was first applied to reduce computational cost, after which candidates were retained only if
\begin{equation}
S^2 \leq 16,
\end{equation}
where $S$ is defined in Eq.~\ref{eq:S}, ensuring consistency with the adopted elliptical positional likelihood model. The local background population was estimated from a circular field of radius $1.5^\circ$ centered on the Fermi-LAT source, excluding the elliptical $4\sigma$ search region described above (rather than from a conventional annulus). The corresponding search and background areas were:
\begin{equation}
A_{\rm bg}=\pi(1.5^\circ)^2-A_{\rm inner},
\label{eq:abg}
\end{equation}

\begin{equation}
A_{\rm inner}=16\pi\sigma_a\sigma_b,
\end{equation}
where $\sigma_a$ and $\sigma_b$ are the $1\sigma$ semi-major and semi-minor axes of the Fermi-LAT positional uncertainty ellipse, respectively.

The X-ray fluxes of all accepted candidates were accumulated to construct a candidate-source flux distribution (prior to background subtraction), while local background sources were retained separately for each Fermi-LAT field. We emphasize that $n(m)$ is therefore computed locally, per Fermi-LAT/PLUID field, from its own $1.5^\circ$ background region, and not from a single pooled background sample across the full survey. In the second pass, these per-field datasets were used to estimate the smooth density functions $q_{\rm shape}(m)$ and $n(m)$ (Sect.~\ref{sec:spatial}), and each candidate was assigned its corresponding values of $f(r)$, $q(m)$, and $n(m)$, thereby constructing the likelihood-ratio workspace ($L_i$; Eq.~\ref{eq:L}) used for posterior probability estimation.

We treat $n(m)$ as a local surface-density KDE with units
$\mathrm{deg}^{-2}\,\mathrm{dex}^{-1}$, while $q_{\rm shape}(m)$ is normalized
as a flux probability density with units $\mathrm{dex}^{-1}$. The counterpart
prior entering the likelihood ratio is then defined as
$q(m)=Qq_{\rm shape}(m)$, so that $\int q(m)\,dm=Q$. The inner and background
KDEs are area-normalized before subtraction, preserving the required units
in $L=q(m)f_{\rm pos}/n(m)$.

\subsection{Estimation of the Global Counterpart Fraction}
\label{sec:qest}

The posterior probability that a given eRASS1 source represents the true counterpart of a Fermi-LAT PLUID was computed following \citet{1992MNRAS.259..413S} as follows:
\begin{equation}
P_{\mathrm{assoc},i}
=
\frac{L_i}
{(1-Q)+\sum_jL_j},
\label{eq:passoc}
\end{equation}
where $L_i$ is the likelihood ratio (Eq.~\ref{eq:L}) for the $i$-th candidate counterpart, and $L_j$ is the same likelihood ratio evaluated for each of the other candidate eRASS1 counterparts $j$ found within the search ellipse of the same Fermi-LAT source, so that the summation $\sum_j L_j$ runs over all candidates associated with that source, including candidate $i$ itself. $Q$ denotes the global counterpart fraction, that is, the fraction of Fermi-LAT PLUIDs expected to possess a detectable eRASS1 counterpart. As shown in Sect.~\ref{sec:spatial}, this form of the posterior is consistent with the adopted normalization $\int q(m)\,dm=Q$ (rather than 1), since $L_i=q(m_i)f(r_i)/n(m_i)=Q\,L_i'$ with $L_i'\equiv q_{\rm shape}(m_i)f(r_i)/n(m_i)$; substituting into Eq.~\ref{eq:passoc} recovers the equivalent, and algebraically identical, form $P_{{\rm assoc},i}=Q L_i'/\left[(1-Q)+Q\sum_j L_j'\right]$ sometimes written with $q_{\rm shape}$ in place of $q$.

We follow the original \citet{1992MNRAS.259..413S} prescription, where $Q$ is defined in Eq.~\ref{eq:Q}. 
In practice, $Q$ is obtained directly from the background-subtracted excess of eRASS1 sources within the Fermi-LAT localization regions, divided by the total number of PLUID targets, $N_{\rm PLUID}$.  This estimator is used to evaluate the posterior probabilities of Eq.~\ref{eq:passoc} throughout the remainder of this work.

\section{Results of the cross-match}
\label{sec:results}
\subsection{Global Counterpart Fraction and Candidate Associations}

Applying the procedure of Sect.~\ref{sec:pluidmatch}, in particular the $Q$-estimator defined in Eq.~\ref{eq:Q}, to the  sample of 1051 PLUIDs, we obtain a global counterpart fraction of
\[Q \simeq 0.0157.\] This value indicates that only a modest fraction of PLUIDs are expected to possess a genuine, detectable eRASS1 counterpart within our adopted search criteria.

With this estimate of $Q$, no PLUID entries pass the conventional $P_{\rm assoc}>0.5$ threshold typically used to define a secure association. Valid candidate cross-matches are, however, found at the lower threshold of $P_{\rm assoc}>0.1$; among these, a number are also recovered by the independent Fermi--eROSITA cross-matching analysis of \citet{Liang2026}, which lends some external support to these lower-confidence associations. These $P_{\rm assoc}>0.1$ candidates are also broadly consistent with the false-discovery rate and empirical purity estimated from the randomized control fields of Sect.~\ref{sec:workspace}.

We stress that a high $P_{\rm assoc}$ identifies a statistically significant X-ray/positional association and not, by itself, confirmation that the eRASS1 counterpart is a pulsar; throughout this section we therefore refer to ``associations'' or ``candidate counterparts,'' reserving ``pulsar candidate'' for the PLUID gamma-ray classification itself.

Given the modest value of $Q$ and the absence of any secure ($P_{\rm assoc}>0.5$) associations, we do not carry out the multi-wavelength flux-ratio, spectral-curvature, and $N_{\rm H}$ analysis of individual matched sources that would otherwise motivate detailed sub-classification (e.g., AGN versus pulsar) of the candidate counterparts; such an analysis is better suited to the smaller, higher-confidence sample that may emerge from deeper X-ray follow-up or later eROSITA data releases (Sect.~\ref{sec:conclusions}).

\subsection{False discovery rate analysis}
\rthis{To assess the reliability of the candidate associations, we performed
150 randomized realizations of the cross-matching procedure. In each realization, the
Galactic longitudes of the PLUIDs were randomized while retaining their
Galactic latitudes, thereby approximately preserving the large-scale
Galactic latitude distribution. The complete cross-matching procedure
was repeated for each randomized catalogue.}

\rthis{For a given association-probability threshold $P_{\mathrm{th}}$,
we counted the number of candidate pairs satisfying
$P_{\mathrm{assoc}}>P_{\mathrm{th}}$ in the real catalogue,
denoted by $N_{\mathrm{real}}(>P_{\mathrm{th}})$, and in each
randomized realization. The mean number of associations across the
randomized catalogues was calculated as}

\[
\left\langle N_{\mathrm{random}}(>P_{\mathrm{th}})\right\rangle
=
\frac{1}{N_{\mathrm{rand}}}
\sum_{k=1}^{N_{\mathrm{rand}}}
N_{\mathrm{random},k}(>P_{\mathrm{th}}),
\]
where $N_{\mathrm{rand}}=150$ is the number of randomized
realizations.
The false discovery rate (FDR) was estimated as
\[
\mathrm{FDR}(P_{\mathrm{th}})=
\min\left[
1,\,
\frac{
\left\langle N_{\mathrm{random}}(>P_{\mathrm{th}})\right\rangle
}{
N_{\mathrm{real}}(>P_{\mathrm{th}})
}
\right].
\]

The corresponding empirical purity was defined as

\[
\mathrm{Purity}(P_{\mathrm{th}})
=1-\mathrm{FDR}(P_{\mathrm{th}}).
\]

\rthis{The FDR was capped at unity when the expected number of
associations in the randomized catalogs was equal to  or exceeded
that in the real catalog. Thresholds for which no real
candidate associations were found were treated as undefined.
The standard deviation of the randomized association counts
was also calculated to quantify the variation across
randomized realizations. The corresponding results are mentioned in Table ~\ref{tab:1}. A plot of the candidate flux distribution within the localization region compared with the expected background distribution  can be found in Fig.~\ref{fig:flux_excess}.}

\begin{table}[htbp]
\centering
\caption{\label{tab:1}False discovery rate (FDR) and empirical purity of
PLUID--eRASS1 candidate associations estimated using 150
randomized PLUID catalogs.}
\label{tab:fdr_results}
\begin{tabular}{ccccc}
\hline
$P_{\mathrm{th}}$ &
$N_{\mathrm{real}}$ &
$\langle N_{\mathrm{random}}\rangle$ &
FDR (\%) &
Purity (\%) \\
\hline
0.01 & 185 & 162.79 & 88.00  & 12.00 \\
0.05 &  37 &  34.20 & 92.43  &  7.57 \\
0.10 &  13 &  15.87 & 100.00 &  0.00 \\
0.15 &   5 &  10.53 & 100.00 &  0.00 \\
0.20 &   3 &   8.05 & 100.00 &  0.00 \\
\hline
\end{tabular}
\end{table}

\begin{figure}
    \centering
    \includegraphics[width=\linewidth]{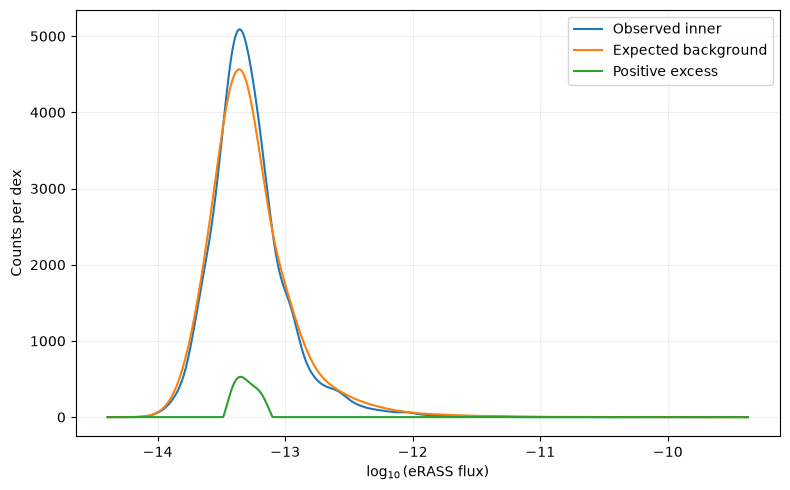}
    \caption{ \rthis{Observed eRASS1 candidate flux distribution within the PLUID
localization regions (blue), compared with the expected background
distribution estimated from the corresponding local control regions
and scaled to the search areas (orange). The green curve represents
the positive background-subtracted excess, obtained by clipping
negative residuals to zero, and is used to construct the
counterpart-flux distribution $q_{\mathrm{shape}}(m)$ entering the
likelihood-ratio calculation. The close correspondence between the
observed and expected background distributions indicates that the
candidate population is largely consistent with chance positional
coincidences. A small positive excess is present around
$\log_{10}(F_{\mathrm{X}})\sim -13.4$ to $-13.1$, suggesting a
limited population-level contribution from potential X-ray
counterparts. However, this excess alone does not establish
individual associations, motivating the subsequent false discovery
rate analysis.}}
\label{fig:flux_excess}
    \label{fig:flux_excess}
\end{figure}

\subsection{Outstanding limitations}
\label{sec:limitations}
\rthis{We now discuss   some limitations of our analysis.}
In particular, the present work  does not  include: 
\begin{itemize}
\item  A quantitative re-examination of why our association probabilities run systematically higher than the pulsar probabilities of \citet{Mayer2024}, given that the two methods use different X-ray priors (Sect.~\ref{sec:intro}). 
\item An injection-recovery completeness test, in which mock counterparts are placed around PLUID positions with offsets drawn from the combined positional covariance and realistic fluxes, to quantify recovery as a function of flux, localization area, and threshold.  
\item A comparison of the empirical purity between low- and high-Galactic-latitude PLUID subsets. 
\end{itemize}
\rthis{We defer a detailed investigation of these issues to future work. }

\section{Conclusions}
\label{sec:conclusions}

We have carried out a systematic cross-match between the 1051 Pulsar-Like Unidentified Sources (PLUIDs) selected from 4FGL-DR4 by \citet{Lorimer2025} and the eROSITA eRASS1 X-ray source catalog, using a likelihood-ratio framework based on the formalism of \citet{1992MNRAS.259..413S} and accounting for the combined positional uncertainties of both surveys. Estimating the global counterpart fraction directly from the background-subtracted excess of eRASS1 sources within the Fermi-LAT localization regions, we obtain $Q\simeq0.0157$, indicating that only a modest fraction of PLUIDs are expected to possess a firmly detectable eRASS1 counterpart. No candidate reaches the conventional $P_{\rm assoc}>0.5$ threshold for a secure association, but a number of candidate matches are identified at $P_{\rm assoc}>0.1$, several of which are also recovered by the independent Fermi--eROSITA cross-match of \citet{Liang2026}.

These results suggest that the great majority of PLUIDs remain undetected in eRASS1, either because their intrinsic X-ray fluxes lie below the eRASS1 sensitivity limit or because their X-ray emission properties differ from those of the eRASS1-detected pulsar population. The candidate associations identified here nonetheless provide a starting point for targeted, deeper X-ray follow-up (e.g., with \textit{Chandra}, \textit{XMM-Newton}, or later eROSITA data releases such as eRASS:3) aimed at confirming or refuting individual PLUID--eRASS1 associations and clarifying the true X-ray properties of this pulsar-candidate population. The outstanding validation tests listed in Sect.~\ref{sec:limitations} are deferred to future work.

\section*{Acknowledgements}
This work was motivated by a very stimulating colloquium on PLUIDS delivered by Dunc Lorimer at NCRA in January 2026. We acknowledge the anonymous referee for several constructive comments and feedback  that helped correct some of the errors in the initial version. 

\bibliography{name}

\appendix

\section{Zhang-style Association Test}
\label{app:zhang}

As an initial cross-matching approach, we implemented a simplified version
of the Poissonian association method of \cite{Zhang2022}. The eRASS1
catalog was restricted to point sources satisfying
$\mathrm{EXT\_LIKE}=0$ and $\mathrm{DET\_LIKE\_0}\geq6$. The 4FGL
localization was represented by its 95\% confidence ellipse, with
semi-major and semi-minor axes $a_{95}$ and $b_{95}$. These were converted
to $1\sigma$ uncertainties using

\begin{equation}
\sigma_{\rm maj}=\frac{a_{95}}{2.4477},
\qquad
\sigma_{\rm min}=\frac{b_{95}}{2.4477}.
\end{equation}

A Fermi-only $4\sigma$ association ellipse was then defined by
\begin{equation}
a_4=4\sigma_{\rm maj},
\qquad
b_4=4\sigma_{\rm min}.
\end{equation}

For an eRASS1 source of flux $S$ within this ellipse, the cumulative source
density was estimated as
\begin{equation}
n_s(>S)=\frac{N(F>S)}{A_{\rm eRASS}}.
\end{equation}
This gives the expected number of background sources.

\begin{equation}
\mu=\pi a_4b_4\,n_s(>S).
\end{equation}

The corresponding probability of finding at least one unrelated source was
then calculated as
\begin{equation}
p_{\rm false}=1-\exp(-\mu).
\end{equation}

Candidates satisfying $p_{\rm false}<0.1$ were retained, with the candidate
having the smallest $p_{\rm false}$ selected when multiple candidates were
present for a given PLUID. The eRASS1 positional uncertainty
(\texttt{POS\_ERR}) was not added to the Fermi localization uncertainty.

\subsubsection{Randomized Longitude Test}

To test the significance of the resulting associations, we randomized the
Galactic longitude while keeping the Galactic latitude fixed. For each
realization,

\begin{equation}
\ell'=(\ell+\Delta\ell)\bmod360^\circ,
\qquad
b'=b,
\end{equation}

\begin{equation}
\Delta\ell\sim\mathcal{U}(5^\circ,355^\circ).
\end{equation}

The complete cross-match was then repeated using the same
$p_{\rm false}<0.1$ criterion. The latitude distribution was therefore
preserved while the original longitude alignment between the PLUIDs and
eRASS1 sources was removed.

The randomized catalogs nevertheless produced a substantial number of
accepted associations, comparable to that obtained for the real catalog.
This indicated that the adopted global surface-density model and
$p_{\rm false}$ threshold were not sufficient to distinguish genuine
PLUID--eRASS1 associations from chance coincidences.

Consequently, this Zhang-style implementation was not adopted for the final
analysis. The method was considered unsuitable for the present dataset
rather than intrinsically invalid, since the required positional refinement
and a sufficiently representative local source-density model were not
available for the PLUID--eRASS1 cross-match.

\end{document}